\documentclass[twocolumn,superscriptaddress,floatfix,preprintnumbers,prd,nofootinbib,aps,10pt]{revtex4-2}

\usepackage[colorlinks=true,breaklinks=true]{hyperref}
\hypersetup{allcolors=[rgb]{0.0 0.0 0.7},linkcolor=[rgb]{0.75 0.05 0.05}}
\usepackage[dvipsnames]{xcolor}
\usepackage{mathtools}
\usepackage{amsmath}
\usepackage{amsfonts}
\usepackage{amssymb}
\usepackage{bbold}
\usepackage{bm}
\usepackage{orcidlink}
\usepackage{microtype}

\newcommand{\ket}[1]{|#1\rangle}
\newcommand{\bra}[1]{\langle#1|}

\newcommand{\bp}{{\bf p}}
\newcommand{\be}{{\bf e}}
\newcommand{\bk}{{\bf k}}

\newcommand{\bK}{{\bf K}}

\newcommand{\bv}{{\bf v}}
\newcommand{\br}{{\bf r}}

\newcommand{\sU}{{\sf U}}
\newcommand{\sH}{{\sf H}}

\newcommand{\sB}{{\sf B}}

\newcommand{\GF}{G_{\rm F}}
\long\def\exclude#1{}

\begin{document}

\title{Spectral splits in electron-capture supernovae are unstable}
\preprint{TIFR/TH/26-37}
\author{Dwaipayan Mukherjee \orcidlink{0009-0005-2204-2249}}
\email{dwaipayan.mukherjee@tifr.res.in}
\affiliation{Tata Institute of Fundamental Research, Homi Bhabha Road, Mumbai, 400005, India}

\author{Damiano F.\ G.\ Fiorillo \orcidlink{0000-0003-4927-9850}}
\email{damiano.fiorillo@gssi.it}
\affiliation{Gran Sasso Science Institute (GSSI), Viale Francesco Crispi 7, 67100 L’Aquila, Italy}

\author{Georg~G.~Raffelt~\orcidlink{0000-0002-0199-9560}}
\email{raffelt@mpp.mpg.de}
\affiliation{Max-Planck-Institut f\"ur Physik, Boltzmannstra\ss e~8, 85748 Garching, Germany}

\author{Basudeb Dasgupta \orcidlink{0000-0001-6714-0014}} 
\email{bdasgupta@theory.tifr.res.in}
\affiliation{Tata Institute of Fundamental Research, Homi Bhabha Road, Mumbai, 400005, India}

\begin{abstract}
The prompt electron-neutrino burst following stellar core collapse admits a form of flavor evolution with a spectral-split formation only in electron-capture supernovae (ECSNe), owing to their steep matter-density gradient. The associated MSW transition drives the initially pure $\nu_e$ flux into a coherent superposition of mass eigenstates, while neutrino--neutrino interactions remain strong. We show that the resulting spatial coprecession,  key to spectral-split formation, is unstable to temporal and spherical symmetry-breaking perturbations. The resulting phase-twist instability is generic; we find that perturbations with a temporal frequency of around $600~{\rm km}^{-1}$ grow by more than fifteen orders of magnitude in amplitude in space as they leave the core. Spectral splits in iron-core supernovae were already understood to be disrupted by nonstationary flavor dynamics. Our result shows that the putative ECSN split is likewise unstable, eliminating the last known setting for regular collective flavor evolution.

\end{abstract}

\maketitle

\section{Introduction}

Spectral splits were among the most striking predictions of collective neutrino flavor evolution \cite{Pantaleone:1992eq, Samuel:1993uw, Pantaleone:1994ns, Samuel:1995ri, Duan:2006an, Duan:2009cd, Duan:2010bg, Tamborra:2020cul, Volpe:2023met, Johns:2025mlm, Raffelt:2025wty, Fiorillo:2026gzy} in supernovae. These sharp boundaries in energy, separating neutrinos that emerge in different mass eigenstates, were first discovered in numerical simulations~\cite{Duan:2006an} and later understood analytically~\cite{Raffelt:2007cb,
Raffelt:2007xt,Dasgupta:2009mg} as a consequence of flavor evolution under the weak field that neutrinos themselves produce. The three-flavor evolution approximately factorizes into
two-flavor sectors associated with the atmospheric and solar mass splittings~\cite{Dasgupta:2007ws}. Yet this picture assumed that flavor evolution shared the stationarity and spherical symmetry of the neutrino outflow. The recognition that collective flavor dynamics need not inherit these symmetries~\cite{Raffelt:2013rqa, Mangano:2014zda, Duan:2014gfa, Mirizzi:2015fva, Abbar:2015mca} marked a paradigm shift in the whole field, leaving the fate of spectral splits in limbo. Here we revisit a special case: the spectral splits predicted during the prompt neutrino burst of an electron-capture supernova (ECSN) \cite{Duan:2007sh, Dasgupta:2008cd, Cherry:2010yc, Cherry:2011fm, Cherry:2013mv, Zaizen:2020xum}, a setting in which regular flavor evolution may still seem viable. We show, however, that the recently identified phase-twist instability \cite{Fiorillo:2026bwb} causes perturbations of this coherent evolution to grow by many orders of magnitude.

Stationarity seemed plausible because the supernova (SN) core evolves over tens of milliseconds, much longer than the time neutrinos take to cross the region of strong mutual interactions. Yet a stationary neutrino outflow need not imply stationary flavor evolution. Earlier studies showed
that collective flavor evolution can develop spatial inhomogeneities~\cite{Mangano:2014zda,Duan:2014gfa}
and temporal instabilities~\cite{Abbar:2015fwa,
Dasgupta:2015iia,Capozzi:2016oyk}, even when the neutrino source is stationary. Fluid dynamics provides a striking analogy in that laminar flows can become unstable to symmetry-breaking perturbations~\cite{rayleigh1880stability} and eventually give way to turbulence.

Attention has therefore shifted toward instabilities of flavor-diagonal neutrino plasmas, in which neutrinos are initially in flavor eigenstates. These systems show their plasma character by supporting collective waves of flavor coherence despite being collisionless \cite{Fiorillo:2025zio, Fiorillo:2026gzy}. The buildup of flavor correlations is naturally understood as runaway emission of flavomons~\cite{Fiorillo:2025npi}, the quanta of flavor waves, by neutrinos flipping their flavor~\cite{Fiorillo:2024bzm, Fiorillo:2024uki, Fiorillo:2024pns, Fiorillo:2025ank, Fiorillo:2025npi, Fiorillo:2025zio, Fiorillo:2025gkw,Fiorillo:2025kko}. Populating a broad spectrum of waves~\cite{Fiorillo:2024qbl,Fiorillo:2025npi,Fiorillo:2026byh} can lead to strongly irregular flavor motion~\cite{Bhattacharyya:2020dhu, Wu:2021uvt, Richers:2022bkd, Nagakura:2022kic, Cornelius:2023eop, George:2024zxz, Urquilla:2024bvf}.  Whether a regular, large-scale flavor field can emerge in this environment remains unclear, although this possibility has been advocated~\cite{Johns:2023jjt, Johns:2024dbe, Johns:2025yxa}. Spectral-split formation relies on precisely such regular evolution.

\begin{figure}
    \centering
    \includegraphics[width=\linewidth]{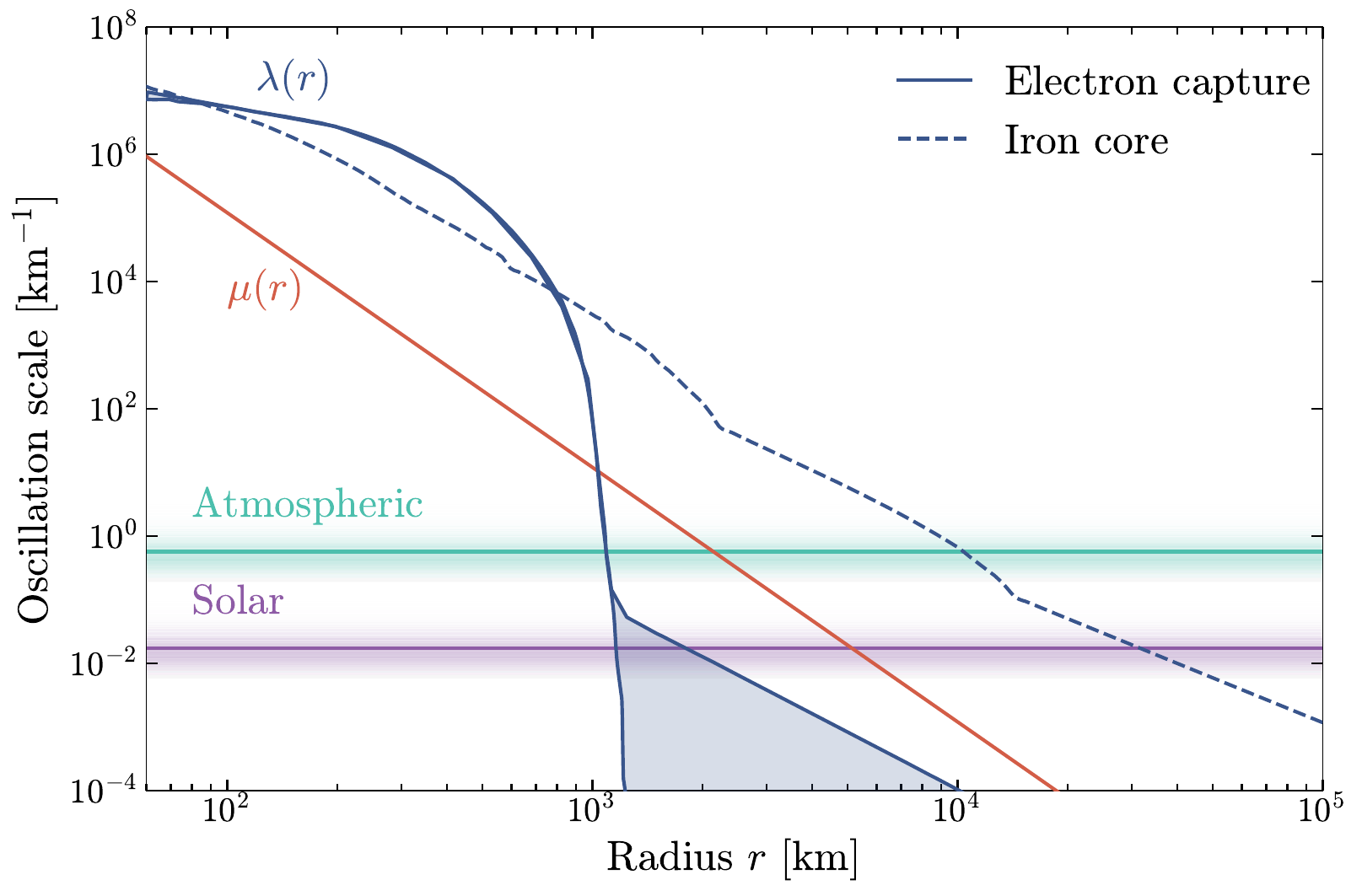}
    \caption{Profile of the matter potential, $\lambda(r)=\sqrt{2}\GF n_e(r)$, for an electron-capture supernova (ECSN; solid blue) and an iron-core supernova (dashed blue), both with progenitor masses near $9\,M_\odot$. The blue shaded region reflects the uncertainty in extending the ECSN density profile beyond the core (see Sec.~\ref{sec:supernova_model}). The red curve shows the effective neutrino–neutrino interaction energy $\mu(r)$. The horizontal teal and purple bands indicate the ranges of atmospheric and solar vacuum oscillation frequencies $w_{H,\bp}$ and $w_{L,\bp}$; thick horizontal lines mark their spectrum-averaged values. Their intersections with $\lambda(r)$ identify the MSW resonance regions. In the ECSN model, these resonances occur where neutrino–neutrino interactions remain strong, in contrast to the iron-core model.}
    \label{fig:SN-profiles}
\end{figure}

\begin{figure*}
    \centering
    \includegraphics[width=0.8\textwidth]{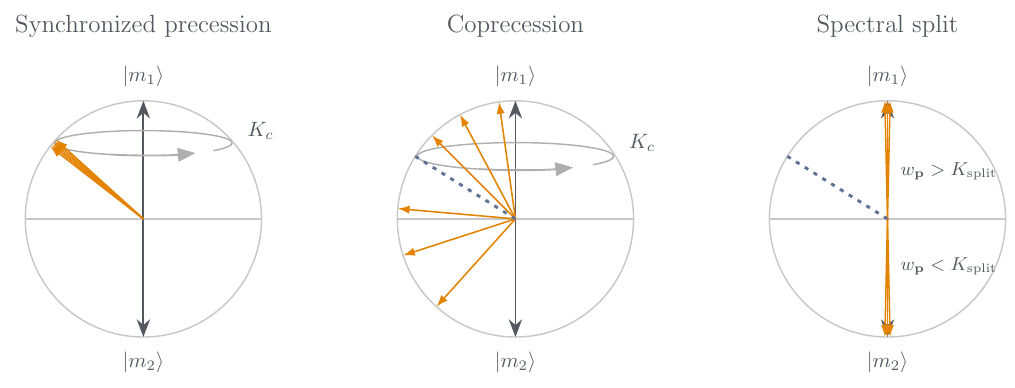}
    \caption{Schematic formation of a spectral split. Each neutrino mode is represented as an isospin, whose state up or down represents one of the two mass eigenstates $|m_1\rangle$ or $|m_2\rangle$. Neutrinos are left in a synchronized precession state after passing nonadiabatically through the MSW resonance: they all precess with a common frequency $K_{\rm c}$ around the mass eigenstate directions. As the neutrino density decreases with increasing radius, they lose alignment and fan out in the plane containing the mass axis, while still precessing in a common plane with an evolving coprecession frequency $K_{\rm c}(r)$. Finally, as the interaction strength vanishes, they are driven to mass-diagonal states. Those with vacuum frequencies larger or smaller than the spectral-split frequency $K_{\rm split}$ arrive at opposite mass eigenstates, representing a spectral split. The value of $K_{\rm split}$ is set by lepton-number conservation.}
    \label{fig:splits}
\end{figure*}

The prompt neutrino burst of an ECSN, however, seems to avoid this problem. Consisting purely of $\nu_e$, it is initially protected against flavor instabilities by its maximal flavor lepton number~\cite{Dasgupta:2021gfs, Johns:2024esf, Fiorillo:2024bzm, Dasgupta:2025quc}. The steep matter gradient characteristic of this class of SNe (Fig.~\ref{fig:SN-profiles}) causes a nonadiabatic MSW transition in a region where the neutrino--neutrino interaction strength $\mu$ remains large, turning this state collectively away from the flavor direction and leaving it in a coherent superposition of mass eigenstates. This MSW-prepared initial state is nondiagonal in both the weak-interaction and mass bases. Nevertheless, it is stable as long as the isospins remain aligned \cite{Fiorillo:2026bwb}.

As $\mu$ decreases with radius, the flavor isospin vectors gradually fan out while remaining in a common plane that precesses around the mass direction. This coprecession~\cite{Raffelt:2007cb, Raffelt:2007xt} is stationary in a rotating frame and evolves adiabatically with radius. Eventually, the isospins settle into opposite mass eigenstates depending on their energy, producing a sharp spectral split. Its position is fixed by lepton-number conservation, as illustrated in Fig.~\ref{fig:splits}. In three flavors, the atmospheric and solar mass splittings drive two successive coprecessions, producing two distinct spectral splits~\cite{Dasgupta:2008cd}.

This elegant choreography relies on coprecessions being stable. However, in our companion paper~\cite{Fiorillo:2026bwb}, we show that these flavor-nondiagonal backgrounds are generically unstable to space-time-dependent wobbles. Unlike the familiar instabilities of flavor-diagonal plasmas, which initially generate flavor coherence, this instability disrupts an already coherent field, much like instabilities of magnetized plasmas. 

Here we investigate whether this instability leads to significant growth in an ECSN outflow and find amplification exceeding fifteen orders of magnitude during spectral-split formation. Thus, while the initial neutrino plasma is stable, the very process that would produce a spectral split creates the conditions for instability, challenging the laminar picture of collective flavor evolution even in this exceptionally favorable setting.

To arrive at these conclusions, we begin in Sec.~\ref{sec:supernova_model} with a brief description of our ECSN reference model. In Sec.~\ref{sec:evolution_equations} we set up the neutrino kinetic equation and reduce it to the stationary, spherically symmetric outflow that serves as our background. Sec.~\ref{sec:stationary_evolution_specrtal_split} reviews how the synchronized MSW transition prepares a coherent superposition of mass eigenstates and how the subsequent adiabatic sequence of coprecessions produces spectral splits, which we then obtain numerically for our three-flavor reference model in both mass orderings. In Sec.~\ref{sec:Phase_Twist_instability} we summarize the phase-twist instability of the coprecession solution identified in our companion paper~\cite{Fiorillo:2026bwb} and use it to estimate the frequencies, wavenumbers, and growth rates expected during split formation. These estimates are then tested against numerical simulations in Sec.~\ref{sec:numerical_pertb_growth}, where we linearize the kinetic equation around the stationary background for both time-dependent and spherical symmetry-breaking perturbations and integrate them numerically along the full radial range, obtaining both the local growth rate and the amplification accumulated across the split-formation region. In Sec.~\ref{sec:discussion_and_conclusion} we conclude with a summary.

Concerning notation, we use $(\omega,k)$ for the frequency and wavenumber of flavor-coherence perturbations and $(\Omega, K)$ for the time and space variation of the coprecession plane. The neutrino vacuum oscillation frequency is denoted by $w_\bp=\Delta m^2/2E_\bp$ with neutrino energy $E_\bp$ of a momentum mode $\bp$. We denote vectors in phase space in boldface, and vectors in flavor space with an arrow, such as $\vec{P}_\bp$ for the flavor polarization vector of a mode $\bp$. Natural units with $\hbar=c=1$ are also understood.

\section{Supernova Model}
\label{sec:supernova_model}

When a massive star has reached an advanced stage of evolution, it has developed a dense core supported largely by electron degeneracy pressure. Usually, nuclear burning proceeds until an iron core forms, beyond which fusion no longer releases energy. Electron captures reduce the electron fraction and thus the degeneracy pressure, contributing to gravitational instability and collapse. On the other hand, for progenitors in the 8--$10\,M_\odot$ range, carbon burning may leave a strongly degenerate O--Ne--Mg core. Neutrino cooling and electron degeneracy can prevent sustained neon burning and iron-core formation. Instead, as the core approaches the Chandrasekhar mass, electron captures trigger collapse. This class of events is called O--Ne--Mg core SN or simply electron-capture SN (ECSN) \cite{Miyaji:1980, Jones:2013wda, Wang:2025bwm, Sato:2026qdg}. The outcome for stars in this mass range depends on several factors, notably metallicity and binarity  \cite{Podsiadlowski+2004, Poelarends+2008, Langer2012}, and could be an O--Ne white dwarf, an ECSN, or an iron-core SN. 

Since the initial stellar mass function decreases steeply with mass, ECSNe could account for a non-negligible fraction of core-collapse SNe, although their actual rate remains uncertain and none has been unambiguously identified. While their explosion energy is small, they are not necessarily faint because of the large progenitor radius or a dense progenitor wind~\cite{Tominaga:2013ala, Moriya+2014}. It has been proposed that SN~1054, which produced the Crab Nebula and Pulsar, could have been an ECSN~\cite{Nomoto:1982a, Nomoto:1982b, Stockinger:2020hse}. The extremely steep density decline outside the core leads to a rapid drop in the accretion rate, allowing explosions even in 1D (spherically symmetric) simulations~\cite{Kitaura:2005bt}. The density profile at the time of collapse is thus much steeper than in typical iron-core models such as the one with comparable progenitor mass shown in Fig.~\ref{fig:SN-profiles}. 

Many commonly used ECSN models derive from Nomoto's original progenitor \cite{1984ApJ...277..791N, 1987ApJ...322..206N, Tominaga:2013ala}. Specifically, our lower profile was digitized from the bottom model of Fig.~1 of Ref.~\cite{Tominaga:2013ala}, whereas the upper profile comes from Ref.~\cite{Janka:2007di}. Both are based on Nomoto's original core, with different stellar envelopes attached to it. As seen in Fig.~\ref{fig:SN-profiles},  it is the original inner density profile that matters for our purposes. For comparison, we also show the density profile of a $9\,M_\odot$ iron-core SN from a spherically symmetric Garching model \cite{Stockinger:2020hse, Heinlein:2026} provided to us by Thomas Janka. 

The key difference is that in the ECSN model, the matter potential crosses the range of vacuum oscillation frequencies at radii where neutrino--neutrino refraction is still strong. The resulting synchronized, nonadiabatic MSW transition leaves the prompt $\nu_e$ burst in a coherent superposition of mass eigenstates. In the iron-core model, the MSW region lies at much larger radii, where neutrino--neutrino refraction is weak. The burst therefore undergoes the usual adiabatic MSW conversion and emerges in a mass eigenstate. By contrast, in the ECSN case, stationary flavor evolution predicts the formation of a spectral split
\cite{Duan:2007sh, Cherry:2010yc, Cherry:2011fm, Cherry:2013mv, Zaizen:2020xum}.

\section{Evolution Equations}
\label{sec:evolution_equations}

\subsection{Neutrino kinetic equation}
\label{sec:neutrino_kinetic_equation}

During the neutronization burst, the emitted flux is dominated by electron neutrinos. We approximate it as an initially pure $\nu_e$ flux and neglect antineutrinos and the other emitted flavors. The flavor content of each neutrino momentum mode $\bp$ is represented by a density matrix $\rho_{\bp}(t,\br)$. In the weak-interaction basis, its diagonal elements give the occupation numbers of the individual flavors, while its off-diagonal elements encode flavor coherence. The density matrix evolves in space and time according to the collisionless kinetic equation~\cite{Dolgov:1980cq, Rudzsky:1990vfu, Sigl:1993ctk, Vlasenko:2013fja, Serreau:2014cfa, Fiorillo:2024fnl, Fiorillo:2024wej, Fiorillo:2026byi}
\begin{equation}\label{eq:kinetic_equation}
    (\partial_t+\bv\cdot\boldsymbol{\nabla})\rho_\bp=i\bigl[\rho_\bp,\sH_{\bp,\mathrm{vac}}+\sH_{\mathrm{mat}}+\sH_{\bp,\nu\nu}\bigr],
\end{equation}
where $\bv=\bp/E$ and $E=|\bp|$. The left-hand side accounts for free streaming, the right-hand side for coherent flavor evolution under an effective Hamiltonian.

The vacuum contribution to the Hamiltonian accounts for flavor oscillations induced by neutrino masses and mixing. It is
\begin{equation}
    \sH_{\bp,\mathrm{vac}}=\frac{{\sf M}^2}{2E_\bp},
\end{equation}
where ${\sf M}^2$ is the squared mass matrix of neutrinos. 

The matter term arises from refraction in the stellar medium. In the region of interest, muons are absent; we also neglect radiative corrections that distinguish between $\nu_\mu$ and $\nu_\tau$, as well as bulk matter motion, leaving
\begin{equation}
    \sH_{\mathrm{mat}}=\lambda {\sf L}.\end{equation}
Here ${\sf L}=\ket{\nu_e}\bra{\nu_e}$ projects onto the electron flavor, while $\lambda=\sqrt{2}\GF n_e$ is the matter potential, with $\GF$ the Fermi constant and $n_e$ the net electron density.

Finally, the neutrino–neutrino refractive contribution to the Hamiltonian is
\begin{equation}
    \sH_{\bp,\nu\nu}=\sqrt{2}\GF \rho^\mu v_\mu,
\end{equation}
where $v^\mu=(1,\bv)$ is the velocity four-vector. The matrix-valued neutrino four-current is
\begin{equation}
    \rho^\mu=\int \frac{d^3\bp}{(2\pi)^3}\rho_\bp v^\mu=\sum_\bp \rho_\bp v^\mu.
\end{equation}
Here we introduce summation as a shorthand for the phase-space integral.

A geometric picture of flavor evolution is particularly useful for understanding the formation of spectral splits. To this end, we decompose the density matrix into its trace and traceless parts~\cite{Dasgupta:2007ws},
\begin{equation}
     \rho_\bp=\frac{n_\bp\mathbb{1}}{N_f}+\frac{\vec{P}_\bp \cdot \vec{\mathbb{G}}}{N_f},
\end{equation}
where $n_{\bp}=\mathrm{Tr}(\rho_{\bp})$ is the total occupation number, $\vec{P}_\bp$ is the polarization vector for $N_f$ flavors, and \smash{$\vec{\mathbb{G}}$} are the generators of SU($N_f$). For three flavors, these are the Gell-Mann matrices, and
$\vec{P}_\bp$ is an eight-dimensional polarization vector.

The solar and atmospheric neutrino mass splittings exhibit a strong hierarchy. In terms of these two scales, the three-flavor vacuum Hamiltonian is
\begin{equation}
    \sH_{\bp,\mathrm{vac}}=w_{L,\bp}\sB_L\pm w_{H,\bp}\sB_H
\end{equation}
where $w_{L,\bp}=\Delta m_{21}^2/2E_\bp$ is the solar splitting and $w_{H,\bp}=|\Delta m_{31}^2|/2E_\bp$ the atmospheric one. In the SN context, these are often called the L and H splittings. The upper and lower signs refer to normal (NO) and inverted mass ordering (IO). The projection matrices are $\sB_L=\ket{\nu_2}\bra{\nu_2}$ and $\sB_H=\ket{\nu_3}\bra{\nu_3}$ in terms of the mass eigenstates. Since $\Delta m_{21}^2\simeq 7.4\times 10^{-5}\,\mathrm{eV}^2$ and $|\Delta m_{31}^2|\simeq 2.5\times 10^{-3}\,\mathrm{eV}^2$ differ by a factor of about 30, we will find that split formation approximately factorizes into two two-state sectors~\cite{Dasgupta:2007ws}. 

For a two-state system, the generators are the Pauli matrices \smash{$\vec{\mathbb{G}}=\vec{\sigma}$}, and the polarization vectors \smash{$\vec P_{\mathbf p}$} have three components. These occupation-weighted vectors provide an intuitive geometric representation of flavor evolution. In this notation, the kinetic equation becomes
\begin{equation}\label{eq:pol_vector_eom}
    (\partial_t+\bv\cdot\boldsymbol{\nabla})\vec{P}_\bp\!=\!\bigl(w_\bp\vec{B}+\lambda \vec{L}+\sqrt{2}\GF \vec{P}^\mu v_\mu\bigr)\times \vec{P}_\bp.
\end{equation}
Here $w_\bp \vec{B}$ is the vacuum term in either two-state system, with $(w_\bp,\vec{B})=(w_{H,\bp},\vec{B}_H)$ or $(w_{L,\bp},\vec{B}_L)$ for the atmospheric or solar sector. We also define $\vec{P}^\mu=\sum_\bp \vec{P}_\bp v^\mu$. The unit vector \smash{$\vec{L}$} defines the flavor axis.

\subsection{Stationary neutrino outflow}
\label{sec:stationary_outflow_equations}

Solving the kinetic equation requires boundary and initial conditions. At an inner radius, where the matter potential is large, neutrinos are approximately pinned to the electron flavor. The neutronization burst lasts much longer than the characteristic flavor-evolution timescale. We therefore consider an outflow with time-independent emission and a stationary matter background.

Before turning to flavor instabilities, we examine the case in which flavor evolution itself is stationary. The solution is then determined by the boundary condition at the inner radius. We further assume global spherical symmetry and axial symmetry of the local angular distribution. The remaining spatial coordinate is $r=|\br|$, while momentum modes are specified by neutrino energy $E=|\bp|$ and radial velocity cosine $v=\mathbf r\cdot\mathbf v/r$. In these variables, the kinetic equation becomes
\begin{equation}\label{eq:density_evolution}
    v\partial_r \rho_\bp+\frac{1-v^2}{r}\partial_v \rho_\bp=i\bigl[\rho_\bp,\sH_{\bp,\mathrm{vac}}+\sH_{\mathrm{mat}}+\sH_{\bp,\nu\nu}\bigr].
\end{equation}
The angular derivative accounts for neutrinos becoming increasingly collinear as they propagate outward. 

Henceforth, the momentum label $\bp$ denotes the pair $(E,v)$, and the summation shorthand becomes
\begin{equation}
    \sum_\bp\rho_\bp=\int_0^{\infty} \frac{E^2}{4\pi^2}
    dE \int_{-1}^{+1}dv\, \rho_\bp.
\end{equation}
The azimuthal integration has already been performed using axial symmetry.

To solve Eq.~\eqref{eq:density_evolution} numerically, it is convenient to follow neutrinos along their trajectories. Their radial velocity is
\begin{equation}
    v(r)=\sqrt{1-\frac{R_\nu^2}{r^2}\left(1-v_R^2\right)},
    \label{eq:neutrino_trajectory}
\end{equation}
where $R_\nu$ is a reference radius, most naturally that of the emission surface of the protoneutron star, and $v_R$ is $v$ at that radius. Since $v_R$ is constant along each trajectory, we use it as an angular coordinate, and the kinetic equation becomes
\begin{equation}\label{eq:evolution_equation_background}
    v(r)\partial_r\rho_\bp=i\bigl[\rho_\bp,\sH_{\bp,\mathrm{vac}}+\sH_{\mathrm{mat}}+\sH_{\bp,\nu\nu}\bigr].
\end{equation}
The radial dependence of $v(r)$ is also included in the neutrino--neutrino Hamiltonian.


\section{Spectral-Split Formation in Stationary Flavor Evolution}
\label{sec:stationary_evolution_specrtal_split}

Before solving the kinetic equation~\eqref{eq:pol_vector_eom} numerically in Sec.~\ref{sec:num_res_stationary_evol}, we revisit the mechanism of MSW-prepared spectral splits developed in Ref.~\cite{Dasgupta:2008cd}, both to gain physical intuition and to formulate it in the multiangle framework needed for our subsequent stability analysis. Returning to Fig.~\ref{fig:SN-profiles}, we recall that deep inside the star, the matter potential $\lambda(r)=\sqrt{2}\GF n_e(r)$ dominates, creating a large weak-potential mismatch between electron-flavored states and the others, suppressing conversion even for large mixing angles. Nontrivial flavor evolution begins as the matter density descends through the MSW resonance region (in Fig.~\ref{fig:SN-profiles}, the intersection of the teal band with the solid blue line). In an ECSN, neutrino--neutrino interactions remain strong across this transition, coupling the evolution of the different energy and angular modes.

\subsection{Synchronized MSW transition}
\label{sec:synchronized_MSW}

One key ingredient of ECSN spectral-split formation during the prompt $\nu_e$ burst is a synchronized MSW transition, which prepares the initial state for the subsequent coprecession of the flavor isospin vectors. We first consider the atmospheric neutrino mass splitting in the two-flavor approximation. The solar transition follows shortly afterward with analogous synchronized dynamics.

In the absence of mutual neutrino interactions, each mode evolves along its trajectory according to its own vacuum oscillation frequency. When these interactions are strong, the flavor isospins instead stick together, like strong magnetic dipoles in an external magnetic field, and evolve in a synchronized manner~\cite{Pastor:2001iu}. If we examine a stationary solution that only varies along the radial coordinate, the synchronization is both across energies and propagation angles. In the geometric picture, even for three flavors and eight-dimensional polarization vectors, these vectors remain approximately aligned, \smash{$\vec P_\bp\simeq|\vec P_\bp|\vec P_1/|\vec P_1|$}, where \smash{$\vec P_1=\sum_\bp\vec P_\bp v$}.

In the atmospheric two-flavor sector, we may thus treat the whole system approximately as an effective single neutrino mode with average vacuum frequency
\begin{equation}
    w_H
    =\frac{\sum_\bp w_{H,\bp} |\vec P_\bp|}
           {\sum_\bp|\vec P_\bp| v},
    \label{eq:synchronized_frequency}
\end{equation}
and similarly in the solar sector. This equation defines the averaging procedure over $\bp$ effected by synchronization. Henceforth, vacuum quantities without the momentum label $\bp$ denote the corresponding synchronized averages.

Summing Eq.~\eqref{eq:density_evolution} over momenta, defining $\rho_1=\sum_\bp v\rho_\bp$, and assuming the alignment condition $\rho_\bp=(n_\bp/n_1)\rho_1$, where $n_\bp=\mathrm{Tr}(\rho_\bp)$, $n_0=\sum_\bp n_\bp$, and $n_1=\mathrm{Tr}(\rho_1)$, we obtain, after integrating the angular derivative by parts,
\begin{equation}
    \partial_r \rho_1+\frac{2\rho_1}{r}=i\Bigl[\rho_1,\sH_{\mathrm{vac}}+ \frac{n_0}{n_1}\sH_{\mathrm{mat}}\Bigr],
\end{equation}
where
\begin{equation}
    \sH_{\mathrm{vac}}=\frac{\sum_\bp n_\bp \sH_{\bp,\mathrm{vac}}}{n_1}.
\end{equation}
The term $2\rho_1/r$ describes the familiar geometrical dilution with $r^{-2}$. It disappears if we use the spherically integrated flux $4\pi r^2 \rho_1$ instead of the local flux. For nearly radial trajectories, $n_1\simeq n_0$, the neutrino number density.

The synchronized description extends directly to three flavors. In the mass basis, the effective vacuum Hamiltonian is
\begin{equation}
    \sH_{\mathrm{vac}}=
    \begin{pmatrix}
        0 & 0 & 0 \\
        0 & w_L & 0 \\
        0 & 0 & \pm w_H
    \end{pmatrix}.
    \label{eq:synchronized_vacuum_hamiltonian}
\end{equation}
Thus, the three-flavor ensemble can be treated as a single effective neutrino mode, with both vacuum frequencies determined by the same synchronized energy. In this basis, the initial pure $\nu_e$ state is not diagonal,
\begin{equation}
    \rho_{\bp,ij}(r=R_\nu)\propto \sU_{ei}^*\sU_{ej},
\end{equation}
where $\sU$ is the PMNS matrix and $R_\nu$ the emission radius.

If the MSW transitions were perfectly adiabatic, the initial $\nu_e$ would evolve into a $\nu_3$ in NO and $\nu_2$ in IO. However, the steep matter gradient causes some nonadiabaticity. Denoting by $P_H$ and $P_L$ the jump probabilities at the two resonances, and using the approximate factorization of the H and L transitions, the mass-eigenstate populations following the synchronized MSW evolutions  are~\cite{Dasgupta:2007ws}
\begin{equation}
    (p_1,p_2,p_3)=
    \begin{cases}
    \big(P_HP_L,\,
         P_H(1-P_L),\,
         1-P_H\big), & \text{NO},\\[2mm]
    \big(P_L,\,1-P_L,\,0\big), & \text{IO}.
    \end{cases}
    \label{eq:msw_populations}
\end{equation}
In IO, there is no atmospheric resonance. These populations are the same for all energies as long as synchronization applies. These expressions specify only the normalized diagonal elements $p_i=(\rho_1)_{ii}/n_1$. The off-diagonal elements depend on position owing to precession, while the initial phases are inessential. The system thus settles into synchronized precession with mass-eigenstate populations determined by the nonadiabaticity of the MSW transitions.

To estimate the jump probabilities, we write the initial electron-neutrino state in the mass basis as
\begin{equation}
    |\nu_e\rangle
    =\cos\theta_{13}|\nu_a\rangle
    +\sin\theta_{13}|\nu_3\rangle,
\end{equation}
where $|\nu_a\rangle=\cos\theta_{12}|\nu_1\rangle +\sin\theta_{12}|\nu_2\rangle$, with the CP phase absorbed into the definition of the basis states. Neglecting the solar mass splitting, $\nu_1$ and $\nu_2$ are degenerate, so that $|\nu_a\rangle$ is also a mass eigenstate. The atmospheric MSW transition then reduces to a two-state problem in the $(|\nu_a\rangle,|\nu_3\rangle)$ sector. After subtracting an irrelevant trace, the corresponding synchronized Hamiltonian is
\begin{equation}
    \sH_H
    =\frac{1}{2}
    \begin{pmatrix}
        \lambda\cos2\theta_{13}\mp w_H
        & \lambda\sin2\theta_{13}\\
        \lambda\sin2\theta_{13}
        & \pm w_H-\lambda\cos2\theta_{13}
    \end{pmatrix},
\end{equation}
where the signs are as usual for NO and IO. In IO there is no resonance, whereas in NO the two eigenvalues approach each other most closely at $\lambda=w_H\cos2\theta_{13}$, with a minimum splitting of $w_H\sin2\theta_{13}$.

The radial resonance width is $\Delta r\sim w_H\sin2\theta_{13}/|\lambda'|$. The adiabaticity parameter, interpreted as the number of oscillations within $\Delta r$, is
\begin{equation}
    \Gamma_H\simeq
    \frac{w_H^2\sin^22\theta_{13}}{|\lambda'|}
    =w_H h_\lambda
    \frac{\sin^22\theta_{13}}{\cos2\theta_{13}},
\end{equation}
where $h_\lambda=|\lambda/\lambda'|$ is the local
matter-density scale height, evaluated at the
resonance.

For the steep ECSN matter profile, with $h_\lambda\sim20\,\mathrm{km}$, $w_H\sim0.5\,\mathrm{km}^{-1}$, and $\theta_{13}=8.6^\circ$, we find $\Gamma_H\simeq1$, indicating that the transition is partially adiabatic. The Landau--Zener approximation yields a jump probability $P_H\simeq\exp(-\pi\Gamma_H/2)$ of order a few tens of percent. For a more accurate estimate based on the double-exponential approximation, see Ref.~\cite{Dasgupta:2008cd}. The full flavor evolution for our setup is investigated numerically in  Sec.~\ref{sec:num_res_stationary_evol}.

The solar transition in the 1--2 sector occurs approximately when $\lambda\cos^2\theta_{13}=w_L\cos2\theta_{12}$. Its adiabaticity parameter is
\begin{equation}
    \Gamma_L\simeq
    w_L h_\lambda
    \frac{\sin^22\theta_{12}}{\cos2\theta_{12}}.
\end{equation}
Although $w_L\ll w_H$, the larger solar mixing angle offsets much of this difference, making the solar resonance only slightly less adiabatic than the atmospheric one.

\subsection{Spectral-split formation}
\label{sec:spectral_split_formation}

The nonadiabatic, synchronized MSW transitions leave the system in an aligned state that is slightly nondiagonal in the mass basis. As the neutrino--neutrino interaction strength $\mu(r)$ decreases and becomes comparable with the vacuum frequencies, the polarization vectors lose alignment. If the background changes slowly enough, they fan out in a common plane, forming a coprecession. We first construct these solutions at fixed local conditions and then follow their variation with radius.

We focus on normal ordering, where the hierarchy $w_L\ll w_H$ separates the evolution approximately into two stages~\cite{Dasgupta:2008cd}. First, the heavier mass state loses alignment among different modes when $\mu\sim w_H$. Later, the two lighter mass states separate when $\mu\sim w_L$.

During the first stage, when $\mu\sim w_H\gg w_L$, the evolution occurs on spatial scales of order $w_H^{-1}\ll w_L^{-1}$. The two lighter mass states remain synchronized, so that we may introduce the normalized state
\begin{equation}
    \ket{\psi}
    =\sqrt{P_L}\,\ket{\nu_1}
    +\sqrt{1-P_L}\,\ket{\nu_2} e^{i\Phi_2}.
\end{equation}
The relative phase $\Phi_2$ evolves slowly as $d\Phi_2/dr\simeq -w_L$. On the atmospheric scale, the ensemble can therefore be treated as an effective two-state system $(\ket{\psi},\ket{\nu_3})$, whose three-dimensional polarization vectors obey
\begin{equation}
    v\frac{d\vec{P}_\bp}{dr}
    =\left[
    w_{H,\bp}\vec{B}_H
    +\sqrt{2}\GF(\vec P_0-v\vec P_1)
    \right]\times\vec{P}_\bp.
    \label{eq:local_stationary_evolution}
\end{equation}
The derivative is taken along the neutrino trajectory. Here $w_{H,\bp}$ is the atmospheric vacuum frequency along $\vec B_H$, while the smaller solar splitting is included in the slow evolution of $\ket{\psi}$. Beyond the MSW region, we neglect the residual matter potential when constructing the coprecessing solutions. Radial symmetry implies $\vec P^\mu=(\vec P_0,\hat{\br}P_1)$, where $\vec P_0=\sum_\bp\vec P_\bp$ and $\vec P_1=\sum_\bp v\vec P_\bp$.

\begin{figure*}
    \centering
    \includegraphics[width=0.9\linewidth]{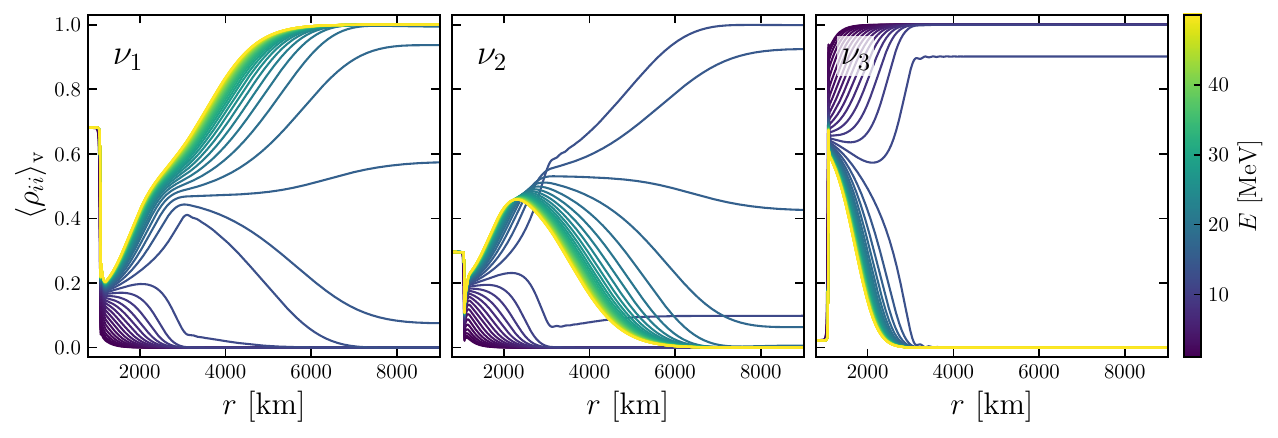}
    \includegraphics[width=0.9\linewidth]{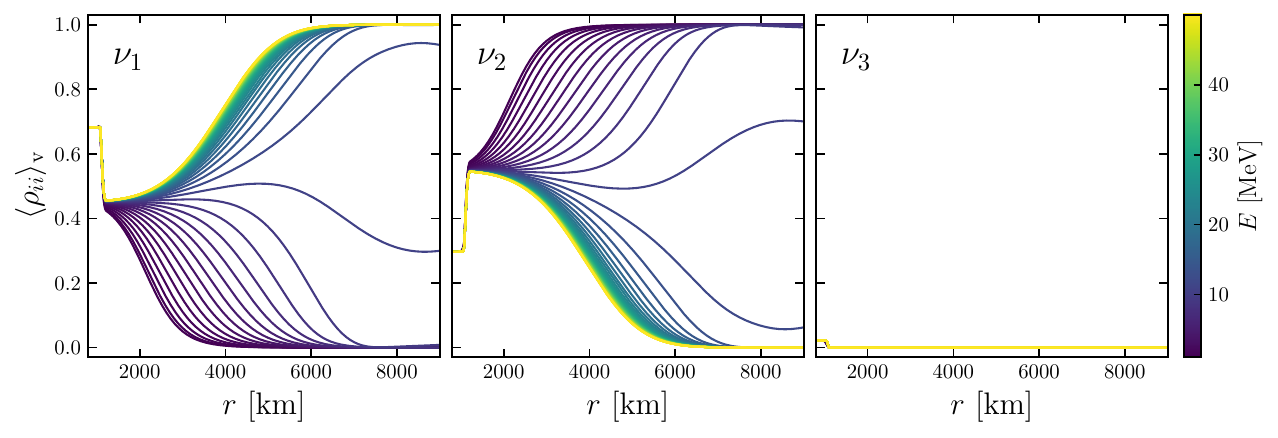}
    \caption{Radial evolution of the angle-averaged mass-eigenstate occupation probabilities $\langle \rho_{ii}\rangle_\bv$ for normal ordering (top) and inverted ordering (bottom). The panels in each row correspond to the mass eigenstates $\nu_1$, $\nu_2$, and $\nu_3$. Colors indicate neutrino energy. After the synchronized MSW transitions, the neutrino--neutrino interaction strength decreases, eventually producing two spectral splits in NO and one in IO.}
    \label{fig:spectral_split_evolution}
\end{figure*}

We seek coprecessing solutions at fixed local conditions, characterized by a spatial wavenumber $K_{\rm c}$,
\begin{equation}
    \frac{d\vec{P}_\bp}{dr}
    =-K_{\rm c}\vec{B}_H\times\vec{P}_\bp.
\end{equation}
These are special cases of the coherent solutions of Refs.~\cite{Fiorillo:2026jgw, Fiorillo:2026att}. Substituting this ansatz into  Eq.~\eqref{eq:local_stationary_evolution} shows that each polarization vector must be collinear with an effective Hamiltonian in the corotating frame,
\begin{equation}
    \vec{H}_{\bp,K_{\rm c}}
    =(w_{H,\bp}+vK_{\rm c})\vec{B}_H
    +\sqrt{2}\GF(\vec{P}_0-v\vec{P}_1).
    \label{eq:coprecessing_hamiltonian}
\end{equation}
For the branch continuously connected to the
initially aligned state, this means 
\begin{equation}
    \vec{P}_\bp
    =|\vec{P}_\bp|
    \frac{\vec{H}_{\bp,K_{\rm c}}}
    {|\vec{H}_{\bp,K_{\rm c}}|}.
    \label{eq:definition_P}
\end{equation}
The moments $\vec P_0$ and $\vec P_1$ entering the effective Hamiltonian must be determined self-consistently by inserting the alignment condition into their definitions.

The initial value of $K_{\rm c}$ is fixed by the synchronized state following the MSW transition. As $\mu(r)$ decreases adiabatically, $K_{\rm c}(r)$ also changes slowly, constrained by the conservation of the total lepton-number flux
\begin{equation}
    L_1=4\pi r^2\sum_\bp v \vec{P}_\bp \cdot \vec{B}_H.
\end{equation}
Eventually, as $\mu(r)$ vanishes, the effective Hamiltonian approaches
\begin{equation}
    \vec{H}_{\bp, K_{\rm c}}=(w_{H,\bp}+vK_{\rm split})\vec{B}_H,
\end{equation}
where $K_{\rm split}=K_{\rm c}(r\to\infty)$. Modes with $w_{H,\bp}>-v K_{\rm split}$ become aligned with the mass axis, while the remaining modes are antialigned. For nearly radial trajectories ($v\to 1$), the transition is essentially a pure energy split with $w_{H,\bp}=-K_{\rm split}$, usually called the spectral split. 

The value of $K_{\rm split}$ is fixed by the conserved lepton-number flux, equal to its initial post-MSW value
\begin{equation}
    L_1\simeq 4\pi r_*^2 \cos \theta_{\rm MSW}\sum_\bp v |\vec{P}_\bp|.
\end{equation}
Here $\theta_{\rm MSW}$ is the initial inclination of the polarization vectors relative to the mass axis and $r_*$ is the radius after the MSW transition. In three flavors, two independent conserved lepton-number fluxes determine the two spectral splits. In NO, the atmospheric split occurs first, followed by a second split in the solar sector.

In NO, neutrinos with $w_{H,\bp}\to\infty$ ($E\to0$) settle into $\ket{\nu_3}$, whereas those at high energies settle into $\ket{\nu_1}$. With $f(E)$ the initial number-flux spectrum, the post-MSW populations in Eq.~\eqref{eq:msw_populations} imply that the fractions eventually occupying $\ket{\nu_3}$ and $\ket{\nu_1}$ are $1-P_H$ and $P_HP_L$. For perfectly sharp spectral splits, the corresponding split energies $E_H$ and $E_L$ therefore satisfy~\cite{Dasgupta:2008cd}
\begin{equation}
\begin{aligned}
    \int_0^{E_H}dE\,f(E)
    &=(1-P_H)\int_0^\infty dE\,f(E),\\
    \int_{E_L}^\infty dE\,f(E)
    &=P_HP_L\int_0^\infty dE\,f(E).
\end{aligned}
\label{eq:three_flavor_splits}
\end{equation}
For $E_H<E<E_L$ neutrinos are in the $\ket{\nu_2}$ state, accounting for the remaining fraction $P_H(1-P_L)$. In IO, the atmospheric MSW resonance is absent, and the corresponding collective evolution involves only the solar sector, producing a single split.

In practice, the two regions of split formation may not be well separated, so their description as successive two-state events is only approximate. However, the three-flavor system admits more general coprecessions with two independent mass-diagonal rotation rates. The separation into atmospheric and solar sectors simplifies the description as it avoids eight-dimensional polarization vectors. What is essential in stationary spectral-split formation is the adiabatic continuation of coprecessions as the interaction strength decreases. Whether these configurations are stable against perturbations is a separate question, to which we turn in Sec.~\ref{sec:Phase_Twist_instability}.

\subsection{Numerical evolution of the stationary background}
\label{sec:num_res_stationary_evol}
To illustrate stationary spectral-split formation, we now solve Eq.~\eqref{eq:evolution_equation_background} numerically, including the steep ECSN matter profile of Fig.~\ref{fig:SN-profiles}, neutrino--neutrino interactions, and the radial variation of the neutrino density and propagation directions. We consider the full three-flavor system in both
mass orderings, with $|\Delta m_{31}^2|=2.5\times10^{-3}\,{\rm eV}^2$, $\Delta m_{21}^2=7.4\times10^{-5}\,{\rm eV}^2$, $\theta_{13}=8.6^\circ$, $\theta_{12}=33.4^\circ$, and $\theta_{23}=48^\circ$~\cite{Capozzi:2025wyn}. The emitted flux consists purely of $\nu_e$, with a Fermi-Dirac spectrum
\begin{equation}
    f(E)\propto\frac{E^2}{\exp(E/T-\zeta)+1},
    \label{eq:FD_spectrum+}
\end{equation}
where $T=2.75\,{\rm MeV}$ and $\zeta=3$.

Neutrinos are taken to emerge from a sphere of radius $R_\nu=60\,{\rm km}$, with a flux distribution that is uniform in $(1-v_R^2)$ over the interval $0.02\leq (1-v_R^2)\leq0.99$, with neutrino energies in the range 1-50 MeV. We adopt a luminosity $L_\nu=3.82\times10^{53}\,{\rm erg\,s^{-1}}$, corresponding to a number luminosity $\dot N_\nu=L_\nu/\langle E\rangle$ with $\langle E\rangle\approx11$~MeV. We use 50 energy modes and 50 emission-angle modes, and the evolution is followed from $r=800$ to $9000\,{\rm km}$. We need not start at $R_\nu$ because the matter potential keeps the neutrinos close to the $\nu_e$ state.

The resulting evolution is shown in Fig.~\ref{fig:spectral_split_evolution} for NO and IO. The synchronized MSW transitions occur around $r\sim1000\,{\rm km}$, after which the modes follow synchronized motion. As the neutrino--neutrino interaction decreases, different energy modes gradually separate. In NO, the occupation of the third mass eigenstate develops a split first, while the subsequent evolution of the two lighter ones produces a second split. In IO, the third mass eigenstate remains nearly unoccupied, and it is primarily the first two mass eigenstates that evolve, producing a single split. The occupations approach nearly constant values at large radii, corresponding to the final spectral distributions.

\begin{figure}
    \centering
    \includegraphics[width=0.95\columnwidth]{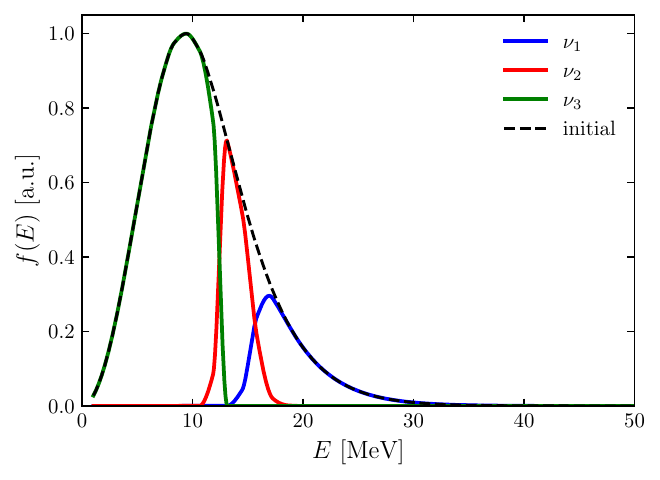}
    \includegraphics[width=0.95\columnwidth]{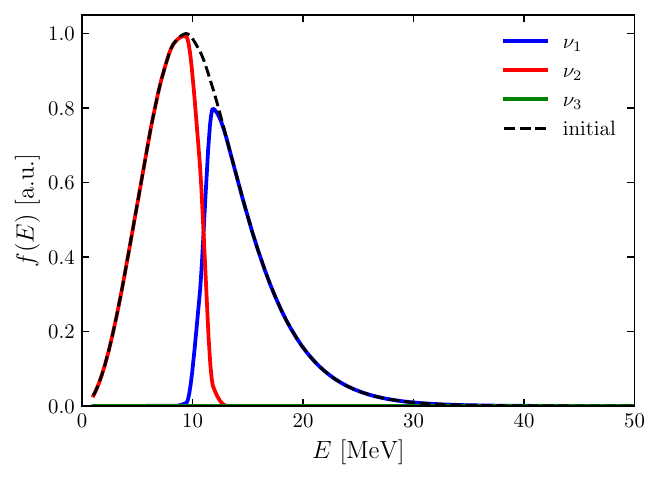}
    \caption{Final neutrino mass-eigenstate spectra
    obtained from stationary three-flavor evolution
    for normal ordering (top) and inverted ordering
    (bottom). The dashed curves show the initial normalized Fermi-Dirac spectrum, while the solid curves show the final spectra of the three vacuum mass eigenstates. As expected, two spectral splits appear in NO, whereas IO produces only a single split.}
    \label{fig:mass_spectra_split}
\end{figure}

Fig.~\ref{fig:mass_spectra_split} shows the final angle-averaged mass-eigenstate spectra for NO (top) and IO (bottom) at the radius $r=9000~{\rm km}$. In NO, two spectral splits develop, corresponding to the atmospheric (between $\nu_3$ and $\nu_2$) and solar (between $\nu_2$ and $\nu_1$) mass splittings, whereas in IO only the solar split appears, and the $\nu_3$ mass eigenstate remains nearly unoccupied, making this an effectively two-state system. We compare the numerical split energies with the analytical predictions~\cite{Dasgupta:2008cd}. In NO, the numerical split energies are $E_H^{\rm num}\simeq12.3\,{\rm MeV}$ and $E_L^{\rm num}\simeq15.5\,{\rm MeV}$. Using the post-MSW populations in Eq.~\eqref{eq:msw_populations} and the conservation-law relations in Eq.~\eqref{eq:three_flavor_splits}, we obtain $E_H^{\rm th}\simeq12.5\,{\rm MeV}$ and $E_L^{\rm th}\simeq15.4\,{\rm MeV}$. For IO, the numerical split occurs at $E_L^{\rm num}\simeq10.9\,{\rm MeV}$, compared with the analytical prediction $E_L^{\rm th}\simeq10.8\,{\rm MeV}$. The agreement confirms the expected spectral-split formation in both mass orderings. However, this regular evolution relies on the stability of the underlying coprecessions. In the following sections, we relax this assumption to show how spatial instabilities can grow during the split formation.

\section{Phase-Twist instability}
\label{sec:Phase_Twist_instability}

Spectral-split formation, in its most idealized form, is an adiabatic sequence of two-flavor coprecessions whose stability can be examined individually. In a companion paper~\cite{Fiorillo:2026bwb}, we identified a new class of flavor instabilities affecting coprecessions, which we dubbed phase-twist instabilities. In this section, we briefly review these results and use them to estimate the relevant temporal and spatial instability scales. We validate these predictions numerically in Sec.~\ref{sec:numerical_pertb_growth}.

A coprecession is identified by the four-vector $\Lambda^\mu=(\Omega_{\rm c},\bK_{\rm c})$ that specifies the
space-time variation of its rotation angle through $\Phi=\Omega_{\rm c} t-\bK_{\rm c}\cdot \br$. For spectral-split formation, the coprecession is locally purely spatial, $\Omega_{\rm c}=0$, with $\bK_{\rm c}$ radially directed. The properties of the coprecession depend on the angular spread $\Delta \theta$ of the polarization vectors. Immediately after the synchronized MSW transition, these vectors are almost aligned
with $\Delta \theta\sim w_H/\mu\ll 1$ for the atmospheric mass splitting. Moreover, the near-radial neutrino directions occupy only a narrow cone with opening angle $\Delta \vartheta\sim R_\nu/r$. 

This parametric description is sufficient to identify the spatial and temporal scales of the phase-twist instability. As shown in Ref.~\cite{Fiorillo:2026bwb}, this instability appears primarily in the hydrodynamic regime, where the effective phase variations are slow compared with microscopic precessions. A schematic dispersion relation was derived in the near-hydrodynamic regime, including the leading kinetic correction. For generality, we consider a disturbance with frequency $\omega$ and wavevector $\bk=(k_T,0,k_L)$, where $k_L$ is the radial component and $k_T$ the transverse component that breaks azimuthal symmetry. We then expect
\begin{eqnarray}
    (\omega-u_R k_L)^2&=&-\Delta \theta^2(a k_L^2\Delta \vartheta^4+bk_T^2\Delta \vartheta^2)
    \nonumber\\[2ex]
    &&\kern-6em{}+\frac{\alpha k_T^4 \Delta \vartheta^4+\beta k_L^4\Delta\vartheta^8+\sigma k_T^2 k_L^2 \Delta \vartheta^6}{H^2}+\ldots,
    \label{eq:growth_rate_approx}
\end{eqnarray}
where $a$, $b$, $\alpha$, $\beta$, and $\sigma$ are dimensionless coefficients of order unity. The arguments leading to this expansion, together with its explicit verification for numerical benchmarks, are laid out in Ref.~\cite{Fiorillo:2026bwb}. For our narrowly directed neutrino beam, the phase velocity is $u_R\simeq 1$. Here $H$ denotes a typical microscopic precession frequency, with $H\sim w_H$ for the atmospheric case.

Equation~\eqref{eq:growth_rate_approx} suffices to understand qualitatively the instability near its maximum. In Ref.~\cite{Fiorillo:2026bwb}, we studied a temporal instability, $\mathrm{Im}(\omega)>0$, of a homogeneous background against an inhomogeneous perturbation with real $\bk$. During spectral-split formation, the situation is reversed: the background is stationary, and evolution is along the radial direction. We therefore seek spatial instabilities, $\mathrm{Im}(k_L)>0$, for modes with specified real $\omega$ and $k_T$. To a first approximation $k_L\simeq \omega/u_R$, and thus beyond that approximation we find
\begin{eqnarray}\label{eq:spatial_growth_rate_approx}
    \left(k_L-\frac{\omega}{u_R}\right)^2&=&-\frac{\Delta \theta^2}{u_R^2}\left(a \frac{\omega^2}{u_R^2}\Delta \vartheta^4+bk_T^2\Delta \vartheta^2\right)
    \\[2ex]\nonumber
    &&\kern-7em{}+\frac{\alpha k_T^4 \Delta \vartheta^4+\beta \omega^4\Delta\vartheta^8/u_R^4+\sigma k_T^2 \omega^2 \Delta \vartheta^6/u_R^2}{u_R^2H^2}+\ldots\,.
\end{eqnarray}
At small $\omega$ and $k_T$, the first term on the right-hand side dominates, giving a spatial growth rate that scales linearly with these parameters. This behavior reflects the hydrodynamic character of the phase-twist instability, which represents a slow, long-wavelength wobble of the coprecession plane; the vanishing growth rate at $\omega=0$ and $k_T=0$ is also required by conservation of refractive energy, which is violated at nonzero $\omega$ and $k_T$ as realized in Ref.~\cite{Fiorillo:2024fnl}. For $\omega\sim H\Delta\theta/\Delta\vartheta^2$ and $k_T\sim H\Delta\theta/\Delta\vartheta$, the growth rate reaches a maximum of order $\mathrm{Im}(k_L)\sim H\Delta\theta^2$, setting its characteristic scale.

We now estimate the associated physical scales. For the atmospheric case, taking $H\sim w_H\sim 0.5\,\mathrm{km}^{-1}$ and $\Delta\theta\sim 0.5$, we expect a maximum growth rate of $\mathrm{Im}(k_L)\sim 0.1\,\mathrm{km}^{-1}$. The expansion in small $\Delta\theta$ is only marginally justified. Numerically, we find a somewhat smaller growth rate, reaching up to $\mathrm{Im}(k_L)\simeq 0.03\,\mathrm{km}^{-1}$. At $r\sim 2500\,\mathrm{km}$, where $\Delta\vartheta\sim R_\nu/r\sim 0.024$, the characteristic frequencies of unstable modes are $\omega\sim H\Delta\theta/\Delta\vartheta^2\sim 400\,\mathrm{km}^{-1}=1.2\times 10^8\,\mathrm{s}^{-1}$, with $k_T\sim H\Delta\theta/\Delta\vartheta\sim 10\,\mathrm{km}^{-1}$. Over a distance of a thousand kilometers, where the spectral split forms, we therefore expect amplification by 10--100 e-folds. Numerically, we find close to 40 e-folds, corresponding to more than fifteen orders of magnitude in amplitude.

At the emission surface, these instabilities must be seeded by temporal fluctuations on timescales of tens of nanoseconds, corresponding to longitudinal inhomogeneities of a few meters, much larger than the scales required to seed traditional flavor-diagonal instabilities. For the transverse-symmetry-breaking modes, the typical scale is comparable. Although $k_T\sim 10\,\mathrm{km}^{-1}$ at the split-formation radius $r\sim 2500\,\mathrm{km}$, these perturbations originate on much smaller scales at the emission radius $R_\nu\sim60\,\mathrm{km}$. The local transverse wavevector scales as $k_T(R_\nu)\sim k_T(r)r/R_\nu\sim 400\,\mathrm{km}^{-1}$. We derive this approximate relation in Appendix~\ref{sec:generalized_symmetry}; physically, it reflects the radial expansion of transverse perturbations.

In summary, we find that inhomogeneities near the emission surface at $R_\nu\sim60\,\mathrm{km}$ on scales of a few meters grow by at least fifteen orders of magnitude while traversing the split-formation region at $r\sim2500\,\mathrm{km}$. We next validate these results by numerically evolving perturbations on the stationary background obtained in~Sec.~\ref{sec:num_res_stationary_evol}.

\section{Global perturbation growth}
\label{sec:numerical_pertb_growth}

In Sec.~\ref{sec:Phase_Twist_instability}, we estimated the growth rate of phase-twist instabilities of coprecessions at fixed local conditions. During spectral-split formation, however, the background varies continuously with radius. Even in the linear regime, we therefore need to determine the accumulated amplification across the entire split-formation region. To this end, we first generalize Eq.~\eqref{eq:evolution_equation_background} to describe time-dependent and nonspherically symmetric perturbations around the stationary background that was obtained in Sec.~\ref{sec:num_res_stationary_evol}. We then follow the evolution of three-flavor perturbations numerically in our ECSN reference model.

\subsection{Global evolution equations}

If spherical symmetry is relaxed, $\rho_\bp(t,\br)$ depends on the global polar and azimuthal angles $\Theta$ and $\Phi$ besides the radial coordinate $r$. Moreover, $\bp=E\bv$ depends on local polar and azimuthal angles through
\begin{equation}
    \bv=\cos\vartheta\be_r+\sin \vartheta\cos \phi \be_\Theta+\sin\vartheta\sin\phi \be_\Phi,
\end{equation}
where $\be_r$, $\be_\Theta$, and $\be_\Phi$ are the local unit vectors associated with the global spherical coordinates. Our earlier angle variable is of course $v=\cos\vartheta$.

Restricting to time-dependent, spherically symmetric perturbations, Eq.~\eqref{eq:evolution_equation_background} is trivially generalized as
\begin{equation}\label{eq:spherical}
    \partial_t\rho_\bp+v_r\partial_r \rho_\bp=i\bigl[\rho_\bp,\sH_{\bp,\rm vac}+\sH_{\rm mat}+\sH_{\bp,\nu\nu}\bigr],
\end{equation}
where $v_r=v(r)$. Further restricting to linear perturbations around the stationary, spherically symmetric background $\rho^{\rm b}_\bp$ obtained in Sec.~\ref{sec:num_res_stationary_evol}, we write \smash{$\rho_\bp=\rho^{\rm b}_\bp+\delta \rho_\bp$}. Likewise, the neutrino--neutrino Hamiltonian splits into $\sH_{\bp,\nu\nu}=\sH_{\bp,\nu\nu}^{\rm b}+\delta \sH_{\bp,\nu\nu}$. To linear order, Eq.~\eqref{eq:spherical} then becomes
\begin{eqnarray}
\bigl(\partial_t+v_r\partial_r\bigr)\delta \rho_\bp&=&i\bigl[\delta \rho_\bp,\sH_{\bp,\rm vac}+\sH_{\rm mat}+\sH^{\rm b}_{\bp,\nu\nu}\bigr]
\nonumber\\ 
    &+&i\bigl[\rho^{\rm b}_\bp,\delta \sH_{\bp,\nu\nu}\bigr].
    \label{eq:general_td_equation}
\end{eqnarray}
The coefficients of this linear evolution equation are time-independent, so we seek solutions of the form  $\delta \rho_\bp\propto e^{-i\omega t}$. For each real value of $\omega$, the perturbation can be evolved radially through Eq.~\eqref{eq:general_td_equation} from an arbitrary boundary value at an inner radius.

Including perturbations that break spherical symmetry introduces considerable additional complications because, in principle, one must account for the full dependence on the global spherical coordinates. However, as shown in our companion paper~\cite{Fiorillo:2026bwb}, the most unstable transverse modes have wavenumbers much larger than $r^{-1}$. At radii $r\gg R_\nu$, neutrino trajectories are nearly radial, so we may consider the evolution along local pencils of neutrino directions. For each direction specified by $\Theta$ and $\Phi$, we can then describe the transverse variation by perturbations of the form $\delta\rho_\bp\propto e^{iL\Theta+iM\Phi}$, treating the evolution along different radial pencils approximately independently.

We may thus orient the local angular coordinates such that $M=0$. As the neutrino outflow expands geometrically, the transverse wavelength of a perturbation grows proportionally to radius, while its angular wavenumber $L$ remains fixed. As shown in Appendix~\ref{sec:generalized_symmetry}, the resulting transverse streaming term modifies Eq.~\eqref{eq:general_td_equation} to
\begin{eqnarray}\label{eq:general_td_asym_equation}
    \kern-2em&&\Bigl(v_r\partial_r-i\omega+\frac{i L \sqrt{1-v_r^2}\cos\phi}{r}\Bigr)\delta \rho_\bp
    \nonumber\\[1ex]
    \kern-2em&&{}=i\Bigl[\delta \rho_\bp,\sH_{\bp,\rm vac}+\sH_{\rm mat}+\sH^{\rm b}_{\bp,\nu\nu}\Bigr]
    +i\Bigl[\rho^{\rm b}_\bp,\delta \sH_{\bp,\nu\nu}\Bigr].
\end{eqnarray}
The generalized stability problem thus depends on both the frequency $\omega$ and the angular wavenumber $L$. Moreover, the perturbations now depend on the azimuthal angle $\phi$, requiring an additional variable in the numerical evolution.

\subsection{Numerical evolution of the perturbations}

We evolve each mode numerically based on Eq.~\eqref{eq:general_td_asym_equation}, permitting us to go beyond the estimate of the local growth rate and deduce the global amplification through the radially inhomogeneous outflow. We evolve the full three-flavor perturbations in normal ordering from $800$ to $9000$ km on the background obtained in Sec.~\ref{sec:num_res_stationary_evol}. For nonzero $L$, we discretized the momentum azimuth $0\leq\phi<2\pi$ using $N_\phi=4000$ uniformly spaced points.

\begin{figure*}
    \centering
    \includegraphics[width=1.00\linewidth]{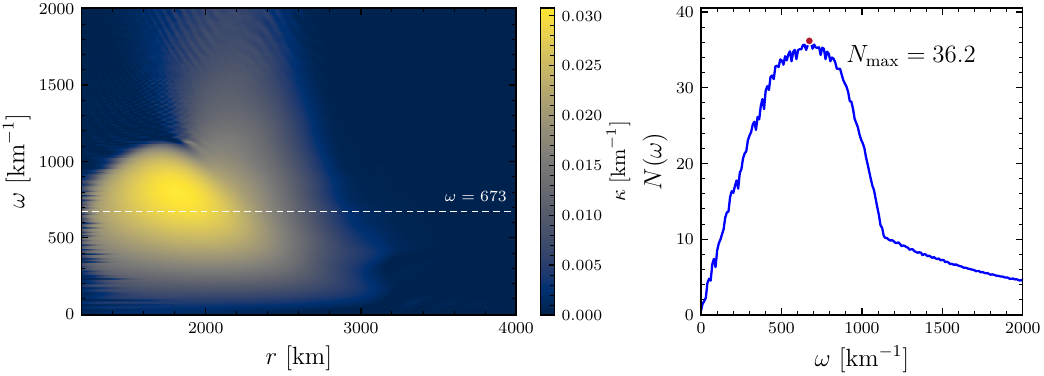}
    \caption{Growth of a linear perturbation about the evolving ECSN background for three flavors in NO.  \textit{Left:} local spatial growth rate
    $\kappa(r,\omega,L)$ defined in Eq.~\eqref{eq:local_growth_rate} at $L=0$. Growth occurs for $r\simeq1200$--$2800\,{\rm km}$, with a maximum rate $\kappa\simeq0.03\,{\rm km}^{-1}$. \textit{Right:} accumulated number of e-folds $N(\omega)=\int\kappa\,dr$ over the full radial range. The amplification peaks at $\omega\simeq673\,{\rm km}^{-1}$ (dashed line in the left panel, red point in the right panel), where the perturbation grows by $N\simeq36$. The small ripples in $N(\omega)$ arise from interference among the discrete angular modes from the emission surface, whose relative phases depend on frequency and accumulate during radial propagation. The ripples are small compared with the broad amplification maximum.}
    \label{fig:instability_map_3flav}
\end{figure*}

For each chosen value of $L$ and $\omega$, we evolve the perturbation radially and determine its amplification. Since for each mode, the perturbation itself depends on the neutrino momentum $\bp$, we define a unique measure of perturbation strength as
\begin{equation}
    \mathcal{A}(r,\omega, L)=\sqrt{\sum_\bp c_\bp \mathrm{Tr}\bigl(\delta \rho_\bp^\dagger \delta \rho_\bp\bigr)}.
\end{equation}
Here $c_\bp$ are the normalized weights of the emitted neutrino
number fluxes, obtained as the product of the Gauss-Legendre energy
weights multiplied by $f(E)$ and the Gauss-Legendre weights in the emission-angle variable, $(1-v_R^2)$, with each factor normalized to unity. These weights are radius independent, so $\mathcal A$ is the flux-weighted rms perturbation amplitude. At each radius, we measure the local growth rate through the growth of this amplitude
\begin{equation}
    \kappa(r,\omega,L)=\frac{d\log\mathcal{A}(r,\omega,L)}{dr}.
    \label{eq:local_growth_rate}
\end{equation}
The overall amplification is then measured by the number of accrued e-folds
\begin{equation}
    N(\omega,L)=\int_{r_{\rm ini}}^{r_{\rm fin}}dr'\kappa(r',\omega,L),
\end{equation}
integrating from the inner radius $r_{\rm ini}=800$ km to the final radius $r_{\rm fin}=9000$ km.

We show in Fig.~\ref{fig:instability_map_3flav} the instability pattern for spherically symmetric modes ($L=0$). The growth rate is substantial for $r$ between 1200 and 2800~km, namely after the synchronized MSW transition, when the neutrinos begin to fan out of their aligned configuration, forming a coprecessing configuration. This is precisely the onset of the phase-twist instability predicted for local configurations in our companion paper~\cite{Fiorillo:2026bwb}. The largest growth rate reaches $\kappa\simeq 0.03\,\mathrm{km}^{-1}$, corresponding to an e-folding length of 30~km, and matching our dimensional estimates in Sec.~\ref{sec:Phase_Twist_instability}. The total amplification accumulated, as measured in the right panel of Fig.~\ref{fig:instability_map_3flav}, reaches up to 36 e-folds for a temporal frequency around $\omega\simeq 673\,\mathrm{km}^{-1}$, corresponding to an overall amplification of roughly fifteen orders of magnitude. The typical frequency of the unstable modes also matches our dimensional predictions.

\begin{figure}
    \centering
   \includegraphics[width=\columnwidth]{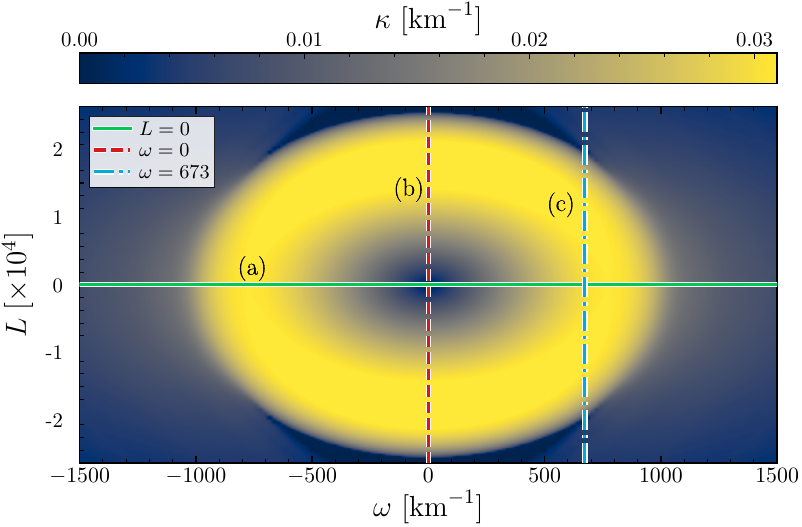}
    \caption{Growth rate $\kappa$ obtained from the linear dispersion relation of the local background configuration at the characteristic radius $r=1876$~km, in the plane $(\omega, L)$. The unstable region is roughly an ellipse, vanishing at the origin where the perturbation reduces to a uniform phase rotation. The three lines mark the paths along which the radial amplification is calculated: (a) $L=0$, spherically symmetric modes; (b) $\omega=0$, stationary modes; and (c) $\omega=673~{\rm km}^{-1}$, the most amplified frequency. }
    \label{fig:donut_instability}
\end{figure}

To confirm that what we are witnessing is indeed the growth of
the phase-twist instability, we also determine, at a representative radius of $r=1876\,{\rm km}$ within the region of substantial perturbation growth during spectral-split formation, the growth rate from the linear dispersion relation of the local background configuration;  we evaluate the growth rate on a $100\times100$ grid in each quadrant of the $(\omega, L)$ plane and show the result in Fig.~\ref{fig:donut_instability}. The quadrants follow the symmetry $\kappa(-\omega, L)=\kappa(\omega, L)$ and $\kappa(\omega,-L)=\kappa(\omega, L)$, which follow from Hermiticity of the linearized evolution and azimuthal symmetry of the background. We note the similarity with the growth rate inferred theoretically in our companion paper~\cite{Fiorillo:2026bwb} for a local coprecession as a function of the longitudinal $k_L$ and transverse $k_T$ wavevectors (see Fig.~S1 therein). Indeed, the temporal frequency $\omega$ here plays the same role as $k_L$, while the local transverse wavenumber is related to the radius as $k_T=L/r$. The structure of the growth rate is identical, confirming the phase-twist nature of the instability we are numerically observing on our three-flavor, global background.

\begin{figure*}
    \hbox to\textwidth{\includegraphics[width=0.33\textwidth]{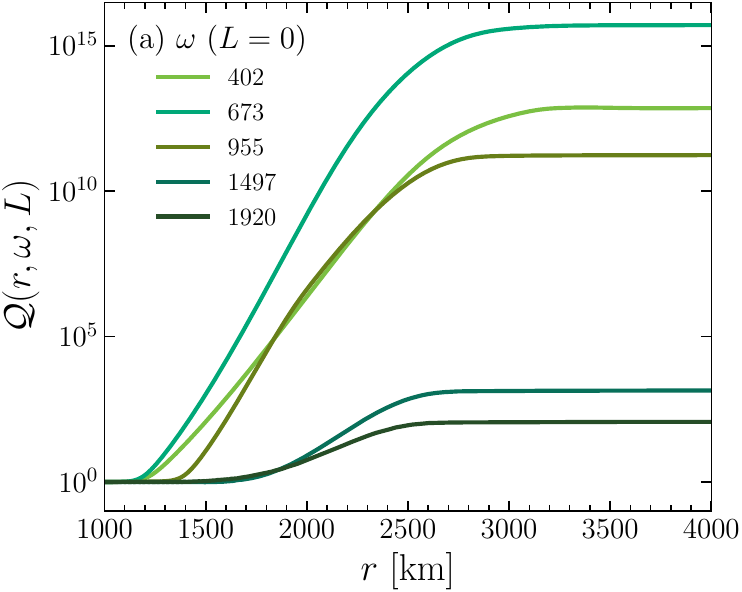}
    \hfill
    \includegraphics[width=0.33\textwidth]{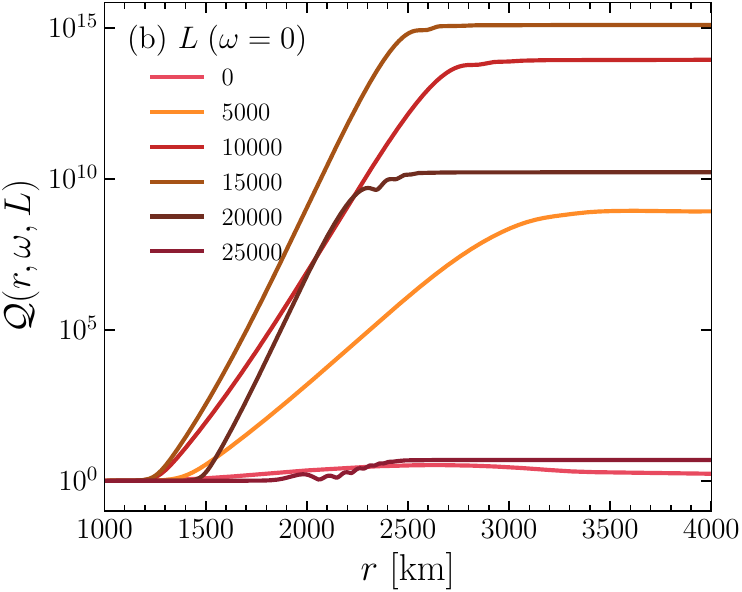}
    \hfill
    \includegraphics[width=0.33\textwidth]{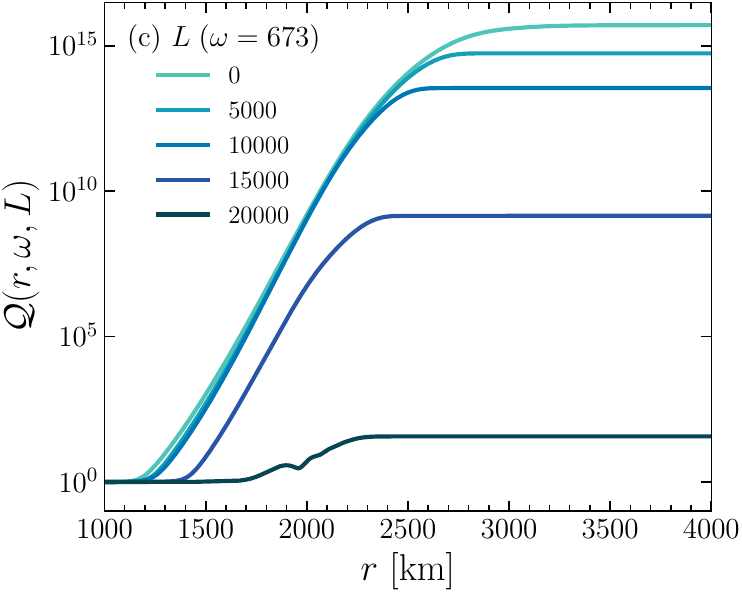}}
    \caption{Radial amplification of linear perturbations,
$\mathcal Q(r,\omega,L)=\mathcal A(r,\omega,L)/
\mathcal A(r_{\rm ini},\omega,L)$, on the evolving three-flavor background in normal ordering. The panels follow the three paths marked in
Fig.~\ref{fig:donut_instability}: varying $\omega$ at $L=0$
(left), varying $L$ at $\omega=0$ (middle), and varying $L$
at $\omega=673\,{\rm km}^{-1}$ (right).
 In the first two panels, the amplification peaks at intermediate $\omega$ and $L$, marking the hydrodynamic-to-kinetic crossover; in the right panel it decreases throughout, the mode being already deep in the kinetic regime.}
    \label{fig:radial_amplification}
\end{figure*}

Finally, we show how the amplification is achieved for each mode radially in terms of the amplification factor
\begin{equation}
    \mathcal{Q}(r,\omega,L)=\frac{\mathcal{A}(r,\omega,L)}{\mathcal{A}(r_{\rm ini},\omega,L)}.
\end{equation}
Fig.~\ref{fig:radial_amplification} shows this factor along three directions in the $(\omega, L)$ plane, which are all highlighted in Fig.~\ref{fig:donut_instability}. 

For $L=0$, we find, as expected, the amplification rising with $\omega$ until the peak at $\omega=673~{\rm km}^{-1}$, and then dropping; this is precisely the transition from the hydrodynamic growth, which gets more rapid with increasing frequency, to kinetic suppression of the instability. In the same way, for $\omega=0$, the instability amplification increases with $L$ until $L\simeq15000$, and then decreases at larger values of $L$. Finally, for comparison, we also fix $\omega=673~{\rm km}^{-1}$, for which the spherically symmetric mode at $L=0$ is most unstable, and we increase $L$; the amplification then decreases with increasing $L$---the large frequency already places the mode deeply in the kinetic regime, so increasing the transverse wavevector strengthens the kinetic suppression and reduces the instability growth.

A final observation concerns the physical scale of the unstable modes. Their temporal frequency $\omega$ is determined by the longitudinal wavevector at the injection radius $R_\nu$. Hence, $\omega\simeq600\,\mathrm{km}^{-1}$ corresponds to a longitudinal wavelength $1/k_L$ of a few meters at the neutrinosphere, seeding the instability. On the other hand, the local value for the transverse wavevector is $k_T=L/r$. Hence, at the instability onset radius $r\sim 1000\,\mathrm{km}$, for the most unstable transverse mode at $\omega=0$ ($L=15000$), the local transverse wavevector $k_T\simeq 15\,\mathrm{km}^{-1}$ is significantly smaller than the longitudinal one---a direct prediction of the theory of phase-twist instabilities~\cite{Fiorillo:2026bwb}.

However, at the actual radius where the perturbations are sourced, namely $R_\nu$, the local wavevector is much larger, $k_T\simeq L/R_\nu\simeq 250\,\mathrm{km}^{-1}$, basically of the same order of magnitude as the longitudinal wavevector. In practice, a circle in the plane $(k_L,k_T)$, or, equivalently, in the plane $(\omega, k_T)$, at a radius of $R_\nu$, is squashed into an ellipse at the onset radius of instability, because $k_T$ decreases by a factor $R_\nu/r$; this creates precisely the anisotropic ellipse of most unstable modes with $k_T\ll k_L$ predicted by the theory of phase-twist instabilities~\cite{Fiorillo:2026bwb}. As a result, the actual physical scale of the seeding inhomogeneities is of a few meters at the neutrinosphere for both spherically symmetric and anisotropic instabilities.

\section{Discussion}
\label{sec:discussion_and_conclusion}

The prompt neutrino burst of an ECSN has long seemed to offer an especially favorable setting for regular collective flavor evolution. Unlike more general SN neutrino outflows, the initially pure $\nu_e$ flux is protected against flavor instabilities while it remains flavor diagonal. Moreover, the steep density gradient causes a somewhat nonadiabatic MSW transition while mutual neutrino interactions are still strong. Because the neutrino oscillations are synchronized, this transition prepares a coherent superposition of mass eigenstates. The subsequent coprecession of this ensemble would produce the familiar spectral splits, provided that this collective motion remains stable.

In our companion paper~\cite{Fiorillo:2026bwb}, we identified the phase-twist instability, which renders coprecessing solutions generically unstable against long-wavelength wobbles of the precession plane. That analysis was local and restricted to two flavors, so it could not determine the cumulative amplification through the split-formation region. Here we extend the analysis to the global, three-flavor problem, developing the linearized equations of motion for both spherically symmetric and transverse-symmetry-breaking perturbations and following their radial amplification in an ECSN model based on Nomoto's progenitor.

We find that the instability develops precisely in the region where the initially synchronized ensemble enters the coprecession regime responsible for spectral-split formation. Although the maximum local growth rate is only about $0.03~{\rm km}^{-1}$, the instability persists over a large radial interval, allowing perturbations to accumulate about 36 e-folds of amplification, or more than fifteen orders of magnitude in amplitude. Thus, the phase-twist instability is not merely a local property of idealized coprecessing solutions, but can produce large amplification during the actual evolution of an ECSN neutrino outflow.

The instability appears when either time translation invariance or spherical symmetry is broken. The local dispersion relation matches that of the phase-twist instability~\cite{Fiorillo:2026bwb}, and both time-dependent and non-spherical perturbations accumulate tens of e-folds. Hence, the regular evolution leading to spectral-split formation is destabilized by the phase-twist mechanism.

Whether this enormous amplification is enough to disrupt spectral-split formation hinges on two questions: (i)~how large are the seed amplitudes and (ii)~how do the growing perturbations evolve nonlinearly? Both are challenging questions that we leave for future study.

In much of the literature on collective flavor evolution, the question of seed amplitudes is left open, implicitly assuming that enormous amplification renders their precise values unimportant. Yet the fate of small-scale slow instabilities in SNe, which are the first to appear, may hinge precisely on this question~\cite{Fiorillo:2025gkw, Fiorillo:2026tee}. In the present case, the seed amplitudes depend on unknown turbulent or thermal fluctuations on meter scales near the neutrino emission surface. These perturbations then propagate outward to the region where spectral-split formation begins. Our numerical evolution starts at an inner radius of 800~km, more than an order of magnitude beyond the emission radius of 60~km. However, since we calculate only linear amplification, our results do not depend on the absolute normalization of the perturbations.

The nonlinear fate of the instability presents the second major challenge. The numerical difficulties are the same as those for fast and slow instabilities of flavor-diagonal plasmas: unstable modes oscillate spatially over meters, yet must be evolved over thousands of kilometers, while interacting nonlinearly with one another. Thus, the phase-twist instability raises the same unresolved questions of nonlinear relaxation that have long bedeviled the study of flavor-diagonal neutrino plasmas.

We have assumed throughout that the temporal frequency of each perturbation remains constant during radial propagation, as is exact for a strictly stationary background. Slow temporal variations of the matter profile, however, may cause the frequency to drift as the perturbations propagate outward. This effect is the temporal analogue of the wavevector drift of flavor waves in spatially inhomogeneous environments~\cite{Bhattacharyya:2025gds, Fiorillo:2026tee}. 

Despite these open questions, we have demonstrated that the coprecessing evolution responsible for spectral-split formation in ECSNe is subject to enormous amplification of time-dependent perturbations and of perturbations that break spherical symmetry. Thus, even this last remaining example of regular collective flavor evolution is linearly unstable, calling into question the survival of spectral splits in any realistic SN neutrino outflow.

\section*{Acknowledgments}

DM and BD acknowledge the support of the Department of Atomic Energy, Government of India, under Project Identification Numbers RTI-4012 and RTI-4013. Computations were carried out on the computing clusters at the Department of Theoretical Physics, TIFR, Mumbai. We would also like to thank Ajay Salve and Kapil Ghadiali for computational support.
GGR acknowledges partial support by the German Research Foundation (DFG) through the Collaborative Research Centre ``Neutrinos and Dark Matter in Astro- and Particle Physics (NDM),'' Grant SFB--1258--283604770, and under Germany’s Excellence Strategy through the Cluster of Excellence ORIGINS EXC--2094--390783311.

\appendix

\onecolumngrid

\section{Generalized symmetry-breaking perturbations}\label{sec:generalized_symmetry}

We provide here a full derivation of Eq.~\eqref{eq:general_td_asym_equation}. As stressed in the main text, the general evolution follows the dependence of $\rho_\bp$ on $t$, $r$, $v$, and $\phi$ as well as global spherical coordinates $\Theta$, $\Phi$. In terms of these coordinates, the streaming operator $\partial_t+\bv\cdot\partial_\br$ on the left-hand side of the transport equation becomes
\begin{equation}
    \nonumber\frac{d\rho_\bp}{dt}=\partial_t\rho_\bp+v\partial_r\rho_\bp+\frac{1-v^2}{r}\partial_v\rho_\bp
    +\frac{\sqrt{1-v^2}}{r}\left[\cos\phi\partial_\Theta+\frac{\sin\phi}{\sin\Theta}\partial_\Phi-\sin\phi \cot\Theta\partial_\phi\right]\rho_\bp.
\end{equation}
To follow the evolution of a small perturbation $\delta \rho_\bp(t,\Theta,\Phi,\vartheta,\phi;r)$ on top of the stationary, axially symmetric background $\rho^{\rm b}_{\bp}(\vartheta,r)$, as a function of radius, we must then solve the perturbation equation
\begin{equation}
    \frac{d\delta\rho_\bp}{dt}=+i[\delta \rho_\bp,\sH_{\bp,\rm vac}+\sH_{\rm mat}+\sH^{\rm b}_{\bp,\nu\nu}]+i[\rho^{\rm b}_{\bp},\delta \sH_{\bp,\nu\nu}].
\end{equation}
From the streaming operator, we see that breaking azimuthal symmetry in the velocity direction, i.e.\ introducing a dependence on $\phi$, immediately breaks spatial isotropy, since $\partial_\phi$ appears multiplied by the spatial coordinate $\cot\Theta$. Hence, a perturbation must depend on both the coupled variables $(\Theta,\phi)$. The most general perturbation depends of course also on $\Phi$. One should then choose a convenient family of perturbations: our streaming operator can be partially diagonalized by the eigenfunctions of the spinning top, i.e.\ $\rho_\bp\propto D^L_{Mm}(\Phi,\Theta,\phi)$ in terms of the rotation matrix for a total angular momentum $L$, an angular momentum along the $z$ axis $M$, and the angular momentum $m$ along the axis aligned with the radius $\br$. The streaming operator is diagonal in $L$ and $M$, while it mixes different values of $m$; therefore, one could determine the evolution of global perturbations within the multiplet $m=-L,..., L$.

On the other hand, this procedure is generally not necessary if we are interested in the dominant instabilities. As we have seen, the most unstable eigenmodes have a transverse wavevector $k_T\gg r^{-1}$. In the angular momentum language, they correspond to modes with $L\sim k_T r\gg 1$. For those modes, we can use a much simpler choice of perturbations, namely those that evolve along individual radii. For $r\gg R_\nu$, where $R_\nu$ is the emission surface, most neutrino characteristics are almost aligned---neutrinos escape nearly radially---and therefore we may evolve the trajectories along each $\Theta$ and $\Phi$ separately, including only their local variation in phase. If we locally take $\rho_\bp\propto \exp[i(L \Theta+M\Phi)]$, the streaming operator becomes
\begin{equation}
    \frac{d\rho_\bp}{dt}=\partial_t \rho_\bp+v\partial_r \rho_\bp+\frac{1-v^2}{r}\partial_v \rho_\bp
    +\frac{\sqrt{1-v^2}}{r}\left[i\sqrt{L^2+\frac{M^2}{\sin^2 \Theta}}\cos(\phi-\beta)\rho_\bp-\sin \phi \cot\Theta \partial_\phi \rho_\bp\right],
\end{equation}
where $\tan\beta=M/(L\sin \Theta)$. We can evolve this equation along each $\Theta$ separately, and locally redefine $L_T=\sqrt{L^2+M^2/\sin^2\Theta}$ and $\phi\to\phi-\beta$. If the variation in $\rho_\bp$ with $\phi$ is sufficiently slow that the last term is negligible compared with the term proportional to $L_T$, we can write
\begin{equation}\label{eq:streaming_final}
    \frac{d\rho_\bp}{dt}=\partial_t\rho_\bp+v\partial_r\rho_\bp+\frac{1-v^2}{r}\partial_v \rho_\bp+\frac{iL_T \sqrt{1-v^2} \cos \phi\rho_\bp}{r}.
\end{equation}
To neglect $\partial_\phi\rho_\bp$, we require $\partial_\phi \rho_\bp \ll L_T/\cot\Theta$. Barring exceptional values $\Theta\to 0$, which can always be eliminated by changing the definition of the $z$ axis, this condition will ultimately be satisfied; indeed, the phase acquired along the radius through streaming is
\begin{equation}
    \Delta \Phi=-iL_T\int\frac{dr}{r} \frac{\sin \vartheta(r)}{\cos \vartheta(r)}\cos \phi\sim -i L_T \cos \phi \Delta \vartheta
\end{equation}
where $\Delta \vartheta\sim R_\nu/r\ll 1$ ensures the applicability of our approximation.

In practice, Eq.~\eqref{eq:streaming_final} follows the propagation of perturbations with a high transverse wavevector along individual radii at fixed $\Theta$ and $\Phi$. The condition that $L_T\gg 1$ ensures that locally we can treat the perturbation as a plane wave, while the condition $R_\nu\ll r$ ensures that neutrinos propagate through only a small angular interval, so that the geometrical variation of the local transverse coordinate frame can be neglected to leading order.

\twocolumngrid

\bibliographystyle{bibi}
\bibliography{References}

\end{document}